\documentclass[a4paper,runningheads,envcountsame,orivec]{llncs}
\usepackage[T1]{fontenc}
\usepackage{amsmath,amssymb}
\usepackage{microtype}
\usepackage[hidelinks]{hyperref}
\newcommand{\N}{\mathbb N}
\newcommand{\B}{\mathbf 2}
\newcommand{\T}{\mathcal T}
\newcommand{\Id}{\mathsf{Id}}
\newcommand{\val}{\mathsf{val}}
\newcommand{\bit}{\mathsf{bit}}
\newcommand{\readout}{\mathsf{read}}
\newcommand{\first}{\mathsf{first}}
\newcommand{\HaltTime}{\mathsf{HaltTime}}
\newcommand{\refl}{\mathsf{refl}}
\newcommand{\num}[1]{\overline{#1}}
\newcommand{\sz}[1]{\lvert #1\rvert}
\newcommand{\obs}{\mathsf{obs}}
\newcommand{\isProp}{\mathsf{isProp}}
\newcommand{\llbracket}{\mathopen{[\![}}
\newcommand{\rrbracket}{\mathclose{]\!]}}
\hypersetup{
 pdftitle={Short Propositions with Long Proofs, or Short Types with Long Programs in Martin-L\"of Type Theory},
 pdfauthor={Yoshihiro Maruyama and Kiyoshi Seya},
 pdfkeywords={dependent type theory, Curry-Howard correspondence, proof length, program size, Hamming distance}}
\begin{document}
\title{Short Propositions with Long Proofs,\texorpdfstring{\\}{}
or Short Types with Long Programs\texorpdfstring{\\}{}
in Martin-L\"of Type Theory}
\titlerunning{Short Propositions with Long Proofs, or Short Types with Long Programs}
\author{Yoshihiro Maruyama\inst{1} \and Kiyoshi Seya\inst{2}}
\authorrunning{Y. Maruyama and K. Seya}
\institute{Department of Mathematical and Information Sciences, Kyoto University\\
\email{maruyama@i.h.kyoto-u.ac.jp} \and
Graduate School of Informatics, Nagoya University\\
\email{seya.kiyoshi.s8@s.mail.nagoya-u.ac.jp}}
\maketitle

\begin{abstract}
Are there propositions whose statements we can grasp but whose proofs all lie beyond our cognitive reach? We study a quantitative version of this question in intensional Martin-L\"of type theory by comparing the source needed to state a problem, compute its answers, and certify them. For any total computable function \(F\) and every sufficiently large bit budget \(H\), we construct two provable propositions, each of length \(O_F(\log H)\). For the first, every exact program for the specified Boolean answers exceeds \(\max\{H,F(H)\}\) bits, as does every proof of the proposition. For the second, \(H\) bits of code suffice to compute the output bits, yet every proof certifying that output exceeds \(\max\{H,F(H)\}\) bits. Even when such solutions are too long for us to read in full, artificial intelligence may still be able to deal with the proofs and programs, and could help mathematicians and computer scientists explore the infinite space of proofs and programs beyond the finitude of human cognition.
\end{abstract}

\section{Introduction}

A mathematician understands a proposition and asks an AI system to prove it. The proof comes back too long to read. Could the statement fit within the reader's budget even if its shortest formal proof exceeds that budget? We show that it can. Fix a reading budget of \(H\) bits for a single complete source expression. For every sufficiently large \(H\), we construct in intensional Martin-L\"of type theory a provable proposition of at most \(H\) bits whose shortest proof has more than \(2^H\) bits (Corollary~\ref{cor:human}). The proposition concerns a machine that prints a finite binary word. From any proof, a fixed operation extracts a program that returns the bit at any requested position. In this example, every program in the theory that returns all those bits already exceeds \(2^H\) bits.

Can the shortest proof still be that long when a short program already returns every bit correctly? We show that it can. In our second construction, a machine halts with a pair of binary words. A lookup program stores the first word and returns any requested bit. The entire program, including its table, fits in \(H\) bits. What remains to be proved is that the specified computation halts with that word as the first component of its output. The proposition fits in \(H\) bits, yet its shortest proof has more than \(2^H\) bits (Corollary~\ref{cor:certbudget}). In both results, we can prescribe any total computable bound in place of \(2^H\).

Under the Curry--Howard correspondence~\cite{Howard,MartinLof}, a proof is itself a program. In the second example, the lookup program and a proof of the proposition have different types. The lookup program takes a position and returns a bit. A proof supplies the first output word together with evidence that the specified computation produced it. From any such proof, we can extract a program that reads the bits of the word.

We formally measure three source lengths in intensional Martin-L\"of type theory \(\T\) as follows. A specification \(A\) has length \(\sz A\). Its Boolean function \(f\) has a shortest implementation of length \(K_{\T}(f)\), and \(A\) has a shortest proof of length \(L_{\T}(A)\). We count bits of source before evaluation, with no bound on running time.

For the first construction, fix a total computable bound \(F:\N\to\N\). The parameter \(n\) indexes the specifications, and \(F(n)\) is the length bound that every proof and every exact implementation must exceed. Taking \(F(n)=2^n\) and \(n=H\) gives the exponential lower bound in the opening paragraph. On input \(n\), a machine in the metatheory evaluates every Boolean program of \(\T\) of length at most \(F(n)+c\) on the same \(O(F(n)+1)\) inputs. The constant \(c\) covers the cost of extracting answers from a proof. A counting argument shows that some truth table differs from each program's table on more than a quarter of those inputs. The machine selects the first such table in lexicographic order. Let \(f_n\) give its bits, extended by zeros beyond the table.

The external algorithm selects the table. Inside \(\T\), the specification describes how to check a proposed finite run of that algorithm. Its source therefore needs only the fixed machine description and the binary numeral for \(n\). For each query, the type \(A_n\) asks for the bit, a step count, and evidence that the machine has halted with that bit by that step. The completed run supplies a proof. A proof of at most \(F(n)\) bits would yield one of the very programs the table disagrees with. Hence, Theorem~\ref{thm:main} gives
\[
 \sz{A_n}=O_F(\log(n+2)),\qquad
 K_{\T}(f_n)>F(n),\qquad L_{\T}(A_n)>F(n).
\]
For \(F(n)=n\), the search cannot be implemented uniformly in \(\T\), since specializing such a program to the binary numeral for \(n\) would give an implementation of length \(O(\log(n+2))\). Recording the output and the first halting time of the same machine yields the same bounds for a mere proposition, a type in which any two proofs are equal (Theorem~\ref{thm:unique}).

In this first construction, the answers alone account for the proof lower bound. Can certifying them cost much more than computing them? At stage \(n\), one computation produces two words. Storing the \(n+1\) bits of the first word gives an exact implementation by table lookup. A proof of \(C_{n,0}\) records this word and certifies its value at the first halting time. Given \(n\), a fixed program can run the machine for the time recorded in the proof and read the \emph{second} word. A short proof for the first word would thus give a short procedure for recovering the second. The lookup table for the first word has \(n+1\) bits regardless of the length of the second word.

How do we choose the second word so that recovering it still requires a long program, even when the first word is known? We construct an externally computable binary sequence in which the two words occur as adjacent blocks. For either block of length \(N\), exact recovery requires at least \(N-O(1)\) bits of typed program and advice, even when the other block is known. The predictor can read every bit outside the block, choose which bit to predict next, and learn the true value after each prediction. Applying the exact recovery result to the second word gives the lower bound on proof length for the first. When errors are allowed, the upper and lower bounds on recovery cost agree to within logarithmically many bits (Theorem~\ref{thm:exterior}).

The recovery bound and the table lookup give matching linear bounds on the shortest implementation length \(K_n\) of the first word. For every total computable \(G:\N\to\N\), Theorem~\ref{thm:certgap} gives a family of word pairs satisfying
\[
 \sz{C_{n,0}}=O_G(\log(n+2)),\qquad
 K_n=\Theta(n+1),\qquad L_{\T}(C_{n,0})>G(K_n)
\]
for all sufficiently large \(n\). The same lower bound \(G(K_n)\) applies to the combined length of any procedure and advice supplying a sufficient simulation time. There is also a proof of length \(O_G(\log(n+2))\) that any two inhabitants of \(C_{n,0}\) are equal.

A product of two mere propositions can give the numerical separation by requiring a proof of both factors and reading the answers from the first. The shared computation explains a further property of our certificates. Its first halting time certifies either output, so a certificate for either word can be converted uniformly into one for the other. Their shortest proofs consequently differ in length by only \(O_G(\log(n+2))\) bits, even though every ordinary program for the second word has length greater than \(G(K_n)\) for all sufficiently large \(n\) (Corollary~\ref{cor:equivalence}).

\subsection{Related Work}
Hrube\v{s} obtains an exponential lower bound on the number of proof lines in intuitionistic propositional logic~\cite{Hrubes}, and Castellan, Clairambault and Dybjer prove that inhabitation is undecidable in a fragment of intensional Martin-L\"of type theory~\cite{Castellan}. Escard\'o and Knapp give a subsingleton interpretation of halting domains~\cite{Escardo}.

Blum~\cite{Blum}, Constable~\cite{Constable} and Meyer~\cite{Meyer} compare program sizes for the same function in different formalisms. Hartmanis shows how the information supplied by a proof of finiteness affects the size bound for an equivalent finite automaton~\cite{Hartmanis}. Our specifications let us measure both the cost of computing a function and the cost of certifying its answers within one type theory.

Shannon counts descriptions to obtain Boolean functions of high circuit complexity~\cite{Shannon}. Lynch, Meyer and Fischer establish complexity lower bounds for recursive sets computed relative to one another~\cite{Lynch}. Daylight, Koolen and Vit\'anyi construct, for each computable time bound, computable sequences whose prefixes require descriptions of at least linear length to compute within that bound~\cite{Daylight}. Vereshchagin and Vit\'anyi study the description length of distortion-bounded approximations to individual data~\cite{RateDistortion}, and Merhav and Ziv study distortion for individual sequences with decoder side information under finite-state resource bounds~\cite{Merhav}. Here, the predictor can query every exterior bit and use feedback from earlier predictions. Its cost is the combined length of its typed program and its advice.

\subsection{Organization of the Paper}

Section~\ref{sec:setting} fixes the type theory and the measure of source length.
Section~\ref{sec:readers} gives two types for the output of a halting computation.
Section~\ref{sec:main} uses these types and a diagonal argument to give short specifications for Boolean functions that require long programs.
Section~\ref{sec:puncture} bounds the cost of recovering a hidden block with an exterior oracle and feedback.
Given any total computable \(G\), Section~\ref{sec:certification} uses exact recovery to construct a proposition whose shortest proof exceeds \(G(k)\) bits, where \(k\) is the shortest implementation length.
Section~\ref{sec:logical} compares the three lengths under a common reading budget.
Section~\ref{sec:discussion} discusses human understanding of AI-generated programs and proofs.

\section{Type Theory and Source Length}\label{sec:setting}

We work in an intensional Martin-L\"of type theory \(\T\) with dependent products, dependent sums, identity types, the empty type, and the natural numbers with induction. An element of \(\prod_{x:A}B(x)\) is a function sending each \(x:A\) to an element of \(B(x)\). An element of \(\sum_{x:A}B(x)\) is a pair \((x,y)\) with \(x:A\) and \(y:B(x)\). When \(B\) is independent of \(x\), we write \(A\times B\) for \(\sum_{x:A}B\). An element of \(\Id_A(a,b)\) is a proof that \(a\) and \(b\) are equal in \(A\).

Fix a predicative universe of small types, with natural number elimination into this universe, as in the calculus of Adjedj et al.~\cite{Adjedj}. This supplies internal decidable equality and order on natural numbers, as well as disjointness of zero and successor. The judgment \(\vdash_{\T}u:A\) says that \(u\) has type \(A\) in the empty context, and \(\num n\) denotes a closed term representing the natural number \(n\). We write \(\pi_1,\pi_2\) for the projections of a dependent pair and \(\refl\) for the reflexivity proof of \(\Id_A(a,a)\).

We use an annotated presentation with decidable checking, an effective evaluation procedure taking each closed natural number term to a numeral, and the ground equality property
\[
    \vdash_{\T}e:\Id_{\N}(\num r,\num s)\quad\Longrightarrow\quad r=s.
\]
The metatheory of the cited calculus gives these properties. In particular, ground equality follows from consistency and the internal separation of distinct numerals. All fixed primitive recursive operations on natural numbers used below are definable by composition and the natural number recursor. Their definitions compute on numeral arguments.

We take the Boolean type to be the finite ordinal
\[
  \B=\sum_{j:\N}\Id_{\N}(j\mathbin{\dot-}1,0),\qquad
  \val(b)=\pi_1(b),
\]
where \(\dot-\) denotes truncated subtraction. We write \(1+j\) for the successor of \(j\). The numerals zero and one, paired with reflexivity, give the two Boolean values. Ground equality and natural number canonicity ensure that the first projection of any closed Boolean evaluates to one of these two numerals. An ordinary program is a closed term \(p:\N\to\B\). We write \(\llbracket p\rrbracket(i)\) for the external numerical value of \(\val(p\,\num i)\).

\paragraph{Coding Convention.}
Fix a binary code for the annotated syntax before choosing any budget. Use constructor tags of fixed width, variables with self-delimiting de Bruijn indices, and an ordered serialization of the immediate subtrees of each constructor. Binders carry their domains, dependent pair introductions carry their type annotations, and application and projections synthesize their result types from their operands. The cost \(\sz u\) is the bit length of the source of \(u\), before evaluation. A tag determines the fields to parse, and each numerical payload is self-delimiting. Parsing a complete term therefore determines its endpoint, so complete sources form a prefix-free set. A local definition carries its full body. Standard defined operations in displays denote their fixed defining terms. Their costs, including any finite machine used by a simulator, enter the constants in the size bounds. A subscript on \(O\) indicates an additional fixed parameter. For example, the constant in \(O_G(\log(n+2))\) may depend on the presentation and the chosen machine for \(G\), and is uniform in \(n\).

If \(C[-]\) is a fixed term context containing its hole once, there is a constant \(c_C\) with
\begin{equation}
             \sz{C[u]}\le \sz u+c_C                                      \label{eq:context}
\end{equation}
for every closed \(u\) for which the expression has the indicated type. Inserting a closed subtree preserves its internal variable indices. All surrounding tags, binders, and annotations in the fixed context have constant cost. For compact numerals, start at zero and read binary digits from left to right, applying the fixed closed function \(j\mapsto 2j\) or \(j\mapsto 2j+1\) at each digit. For example, \(13=(1101)_2\) gives \(\num{13}=D_1(D_0(D_1(D_1(0))))\), where \(D_0(j)=2j\) and \(D_1(j)=2j+1\). Each application contains one copy of the prefix already written. Thus, the term \(\num n\) reduces to the numeral for \(n\) and has length at most \(a_0+b_0\lceil\log_2(n+2)\rceil\), for constants \(a_0,b_0\) depending only on the fixed presentation. Its unary normal form \(S^n(0)\), where \(S\) denotes successor, has source length \(\Theta(n+1)\) under the same coding convention. In particular, a literal truth table packed into a natural number costs at most a constant per bit.

\begin{definition}[Proof length and implementation length]
For an inhabited closed type \(A\) and an external function \(h:\N\to\{0,1\}\) computed by some closed program of \(\T\), define
\begin{align*}
 L_{\T}(A)&=\min\{\sz u : {}\vdash_{\T}u:A\},\\
 K_{\T}(h)&=\min\{\sz p : {}\vdash_{\T}p:\N\to\B,\
                         \llbracket p\rrbracket(i)=h(i)\ \text{for all }i\}.
\end{align*}
\end{definition}
For an inhabited closed type \(A\) and a term context \(O[-]\), we call \(f\) the observable function of \(A\) under \(O[-]\) if every closed \(u:A\) yields an ordinary program \(O[u]:\N\to\B\) with \(\llbracket O[u]\rrbracket=f\).
Let \(R(i,b)\) be a type family in context \(i:\N,\ b:\B\). For a closed term \(u:\prod_{i:\N}\sum_{b:\B}R(i,b)\), its Boolean observation is the ordinary program \(\obs[u]=\lambda i:\N.\,\pi_1(u\,i)\). The syntax of this context is independent of \(R\). Equation~\eqref{eq:context} gives a common additive cost for observing any such term. All equalities of external functions below mean agreement on every numerical input.

\section{Two Types for a Completed Computation}\label{sec:readers}

We use two types for the output of the same machine. For each query, an inhabitant of the first type returns a bit and
an upper bound on the machine's halting time. An inhabitant of the second type records the numerical output and the
first halting time. Any two inhabitants of this second type are equal.

\paragraph{A Bounded Reader.}
Fix a deterministic machine \(M\) taking a natural number as input and
producing a natural number as output upon halting. Represent a machine configuration by two stacks of digits in a fixed base,
the symbol under the head, and the control state. Initialization, one transition, the halt test,
and output decoding are primitive recursive. A transition uses division
and remainder by the base and a finite table lookup. Let \(c_M(x,t)\)
be the configuration after \(t\) steps, with halted configurations absorbing.

Define \(\readout_M(x,t,i):\N\) by inspecting \(c_M(x,t)\). On a
running configuration, it returns zero. On a halted configuration with
output \(w\), it returns \(1+\val(\bit(w,i))\). Thus, zero records a
pending computation, and the two positive answers record the two bits.
Here, \(\bit(w,i)\) reads binary digit \(i\) of \(w\), starting at the
least significant digit and extending with zeros. Inside \(\T\), it is the
Boolean-valued primitive recursive lookup. In an external function, we take
its numerical value.
Inspecting the configuration first lets a closed simulation reduce to
a bit lookup while the query index is still a variable.

In the context \(x:\N\), define
\begin{equation}
 B_M(x)=
 \prod_{i:\N}\sum_{b:\B}\sum_{t:\N}
 \Id_{\N}\bigl(\readout_M(x,t,i),\,1+\val(b)\bigr).
 \label{eq:spec}
\end{equation}
At each \(i\), a proof supplies a bit \(b\), a step count \(t\), and evidence that
by step \(t\) the machine has halted with \(b\) as bit \(i\) of its output. For fixed \(M\), the source length of the bounded reader
includes the encoding of the transition table.

\begin{lemma}[Specifying a completed computation]\label{lem:reader}
Suppose \(M(n)\) halts with numerical output \(w\). Then \(B_M(\num n)\)
is inhabited. The Boolean observation of every closed inhabitant computes
\(i\mapsto\bit(w,i)\). Moreover, for some constants \(a_M,b_M\),
\[
 \sz{B_M(\num n)}\le a_M+b_M\lceil\log_2(n+2)\rceil
 \qquad(n\in\N).
\]
\end{lemma}
\begin{proof}
Let \(t_0\) be the number of steps in a completed run. Using the
usual notation for nested dependent pairs, take
\begin{equation}
 u=\lambda i:\N.\,
 \bigl\langle\bit(\num w,i),\,
        \langle\num{t_0},\refl\rangle\bigr\rangle .
 \label{eq:witness}
\end{equation}
Indeed, \(c_M(\num n,\num{t_0})\) reduces to a particular halted
configuration. The decoded output and \(\num w\) reduce to the same numeral. Thus,
with the bit and time from~\eqref{eq:witness}, the two sides of the
identity in~\eqref{eq:spec} are definitionally equal in the context
\(i:\N\), so \(\refl\) proves the identity. Pair annotations in
the chosen syntax are obtained from~\eqref{eq:spec}.

Conversely, evaluate any closed inhabitant on \(\num i\).
Its bit has numerical value \(b\in\{0,1\}\), its time field has
numerical value \(s\), and its last projection gives a closed identity
proof between natural numbers. Ground equality implies that the reader
at time \(s\) returned \(1+b\). The configuration at that time was
therefore halted. Determinism and absorption give output \(w\), so
\(b\) is digit \(i\) of \(w\). Finally, insertion of the binary numeral
in the fixed type expression~\eqref{eq:spec} costs at most
\(O_M(1+\log(n+2))\) bits, including its finitely many occurrences
in fully written annotations.\qed
\end{proof}

\paragraph{A First Halting Time.}
For any small type \(Y\), write
\[
          \isProp(Y)=\prod_{u,v:Y}\Id_Y(u,v).
\]
We call \(Y\) a \emph{subsingleton}, or \emph{mere proposition}, if \(\isProp(Y)\) is inhabited. A term of this type gives, for any \(u,v:Y\), a proof that \(u=v\). If \(M(n)\) first halts at \(t_0\), both \(t_0\) and \(t_0+1\) certify the same bit in \(B_M(\num n)\). Recording the first halt fixes the time field as well as the output, making the type of run records a subsingleton. Each completed run supplies an inhabitant.

For a fixed machine \(M\), define \(\first_M(x,t):\N\) as follows. It is
\(1+w\) when the first halted configuration on input \(x\) occurs at
time \(t\) with output \(w\), and zero otherwise. This is a bounded
test. At time zero, it checks the initial configuration. At a positive
time, it checks that the preceding configuration is running and the
current one is halted. Set
\begin{equation}
 S_M(x)=\sum_{w:\N}\sum_{t:\N}
         \Id_{\N}\bigl(\first_M(x,t),1+w\bigr).
 \label{eq:unique}
\end{equation}
For \(u:S_M(x)\), the word-reading context
\(W[u]=\lambda i:\N.\,\bit(\pi_1 u,i)\) reads the digits of the stored output.

\begin{lemma}[Uniqueness of the recorded run]\label{lem:unique}
The type theory proves \(\prod_{x:\N}\isProp(S_M(x))\).
If \(M(n)\) halts with output \(w\), then \(S_M(\num n)\) is inhabited
and the output stored in every closed inhabitant is \(w\).
\end{lemma}
\begin{proof}
Work internally with two elements \((w,t,e)\) and \((w',t',e')\) of
\(S_M(x)\). Both \(\first_M(x,t)\) and \(\first_M(x,t')\) are successors. From the
definition of \(\first_M\) and disjointness of zero and successor,
the configurations at \(t,t'\) are halted and each has a running
predecessor whenever its time is positive. By induction on \(j\), a
halted configuration at \(t\) remains the same at \(t+j\). At each
time \(t+j+1\), the predecessor is therefore halted. If \(t'>t\), the machine has already halted by step \(t'-1\),
contradicting the assumption that it first halts at \(t'\). Thus, \(t'\le t\)
by decidable comparison. Interchanging the two records gives \(t\le t'\), hence
an identity \(t=t'\).
Substituting this identity into \(e,e'\) gives \(1+w=1+w'\), hence
\(w=w'\) by successor injectivity.

For fixed \(a:A\), identity elimination reduces a claim about \(b:A\) and
\(p:\Id_A(a,b)\) to its instance at \(a\) and \(\refl:\Id_A(a,a)\).
Applying it to the equalities of the two numerical fields puts
\(e\) and \(e'\) in the same identity type of natural
numbers. Decidability of equality on \(\N\) gives uniqueness of its
identity proofs by Hedberg's theorem~\cite{Hedberg}. Identity elimination
on the field identities, followed by congruence of pairing, now gives
an identity of the original nested pairs. All steps are uniform in
\(x\). For the last assertion,
take the actual first halting time \(t_0\). Then
\((\num w,\num{t_0},\refl)\) inhabits~\eqref{eq:unique} by computation,
and the internal uniqueness proof identifies every inhabitant
with it.\qed
\end{proof}

\section{Short Types with Long Boolean Implementations}\label{sec:main}

We construct a Boolean function whose truth table separates it from every program of at most \(k\) source bits. The construction evaluates these programs on a common test set and selects a table outside the Hamming balls around their tables. Both types of Section~\ref{sec:readers} specify the output of the same machine.

\subsection{A Truth Table Far from Every Short Program}\label{sec:diagonal}

For a source budget \(k\), put \(L_k=8(k+1)\) and \(I_k=\{0,\ldots,L_k-1\}\).
A Boolean program \(g\) determines the word
\[
  v_g=\bigl(\llbracket g\rrbracket(0),\ldots,
            \llbracket g\rrbracket(L_k-1)\bigr)\in\{0,1\}^{L_k}.
\]
For words \(v,w\) of the same length, their Hamming distance \(d(v,w)\)
is the number of positions at which they differ. For words of positive length, the relative Hamming distance is this number divided by their length. We select a word at distance
greater than \(L_k/4\) from every \(v_g\) with \(\sz g\le k\).

\begin{lemma}[Finite separation]\label{lem:diagonal}
There is a deterministic machine \(D\) that, on each input \(k\), halts
with a natural number \(m_k\). Let \(h_k(i)=\bit(m_k,i)\), where
\(\bit(m,i)\) reads binary digit \(i\) of \(m\), starting at digit zero
and extending with zeros. The function \(h_k\) vanishes outside \(I_k\).
For every closed \(g:\N\to\B\) with \(\sz g\le k\),
\begin{equation}
  \#\{i\in I_k:\llbracket g\rrbracket(i)\ne h_k(i)\}>L_k/4.
  \label{eq:distance}
\end{equation}
Moreover, there are constants \(a,b\) independent of \(k\) such that
\(k<K_{\T}(h_k)\le a+bL_k\).
\end{lemma}
\begin{proof}
Write \(L=L_k\). There are at most \(2^{k+1}-1\) binary sources of
length at most \(k\), counting the empty string. Each source that checks
at type \(\N\to\B\) contributes one word. A Hamming ball of radius \(L/4\)
centered at that word has size
\[
 V=\sum_{j=0}^{L/4}\binom Lj
 \ \le\ 3^{L/4}\sum_{j=0}^{L}\binom Lj 3^{-j}
 \ =\ 3^{L/4}(4/3)^L.
\]
The inequality weights each term in the partial sum by
\(3^{L/4-j}\ge1\). The fraction of the Boolean cube covered by all
the balls is therefore strictly less than
\[
 2^{k+1}\,3^{L/4}(2/3)^L
   =\left(\frac{512}{729}\right)^{k+1}<1 .
\]
Choose the lexicographically first uncovered word \(w_k\), using
\(0<1\) and reading coordinates in increasing index order.

The machine \(D\) enumerates the sources, checks each at the indicated
closed function type, and evaluates each accepted program at all \(L\)
inputs. Type checking terminates for every candidate, and every accepted program
evaluates to a Boolean value on each test input. Thus, \(D\) computes the entire list of tables. Testing words in lexicographic order finds \(w_k\). The machine returns
\(m_k=\sum_{i<L}w_k(i)2^i\). Binary digit lookup gives the required
zero-padded word, and the choice of \(w_k\) gives~\eqref{eq:distance}.

Any exact implementation agrees on every test input, so its length
exceeds \(k\). Conversely, use the term
\(\lambda i:\N.\,\bit(\num{m_k},i)\). The bit operation is primitive
recursive, with a Boolean result obtained by branching on its numerical
digit. Since \(m_k<2^L\), its binary numeral contributes at most a fixed
cost per digit. This gives the upper bound.\qed
\end{proof}

\begin{corollary}[Number of test inputs]\label{cor:optimal}
Suppose every program of at most \(k\) bits differs from a given word
somewhere on the initial segment of length \(L\). Then \(k<a+bL\) for
some fixed constants \(a,b>0\) of the presentation. Thus, any initial segment
witnessing a disagreement for every program of at most \(k\) bits has length
\(\Omega(k)\), so the initial-segment length in Lemma~\ref{lem:diagonal}
is asymptotically optimal.
\end{corollary}
\begin{proof}
The zero-padded word has a digit-lookup implementation of length at most
\(a+bL\), by the final construction in the lemma. This program agrees
at every position, so its length exceeds \(k\).\qed
\end{proof}

\subsection{From a Table to a Specification}

The selector in Lemma~\ref{lem:diagonal} takes the program budget as input. Composing the selector with a machine for a total computable \(F\) lets us specify the budget \(F(n)\) by writing \(n\) in binary. For fixed \(F\), the resulting type has length \(O_F(\log(n+2))\).

A family of types \(A_n\) is \emph{effective} if a single metatheoretic algorithm takes \(n\) to the source code of \(A_n\).

\begin{theorem}[Short types with long implementations]\label{thm:main}
For every total computable function \(F:\N\to\N\), there is an effective
family of closed dependent function types \(A_n\) with the following
properties. Each \(A_n\) is inhabited and has length at most
\(C_F+D_F\lceil\log_2(n+2)\rceil\), for constants \(C_F,D_F\) independent of \(n\). The observations of all its closed
inhabitants compute the same function \(f_n:\N\to\{0,1\}\), and
\begin{equation}
                 L_{\T}(A_n)>F(n),\qquad K_{\T}(f_n)>F(n).              \label{eq:lengths}
\end{equation}
There is a constant \(c\) of the presentation such that, on the first
\(8(F(n)+c+1)\) inputs, the truth table of \(f_n\) has relative Hamming
distance greater than \(1/4\) from that of every ordinary program of at
most \(F(n)\) bits.
The function \(f_n\) has an exact implementation of length
\(O(F(n)+1)\).
\end{theorem}
\begin{proof}
Choose an integer \(c\) bounding the additive cost in~\eqref{eq:context}
for both fixed contexts \(\obs[-]\) and \(W[-]\). Fix a machine
for \(F\), and let \(M_F\), on input \(n\), compute \(k=F(n)+c\)
and then run the selector \(D\) of Lemma~\ref{lem:diagonal} on \(k\).
This deterministic computation halts with output \(m_k\). Define
\[
             A_n=B_{M_F}(\num n),\qquad f_n=h_k .
\]
Lemma~\ref{lem:reader} gives inhabitation, a common observable function,
and the type-size estimate. The machine for \(F\) occurs in the fixed
description of \(M_F\), so it contributes to \(C_F,D_F\).
To construct the source of \(A_n\), substitute \(\num n\) for \(x\)
in the fixed type expression \(B_{M_F}(x)\).

If \(u:A_n\) is closed, \(\obs[u]\) computes \(h_k\). Consequently,
\[
     \sz u+c\ \ge\ \sz{\obs[u]}\ \ge\ K_{\T}(h_k)\ >\ k=F(n)+c.
\]
Taking the minimum over \(u\) proves the first inequality
in~\eqref{eq:lengths}. The bound on \(K_{\T}\), the Hamming distance on
the common initial segment \(I_k\), and the upper bound for exact
implementation all follow from Lemma~\ref{lem:diagonal}.\qed
\end{proof}

\begin{theorem}[Short mere propositions with long proofs]\label{thm:unique}
For the same \(F\) and functions \(f_n\) as in Theorem~\ref{thm:main},
there are inhabited types \(Q_n\) of length \(O_F(\log(n+2))\) such
that \(L_{\T}(Q_n)>F(n)\). The type \(\isProp(Q_n)\) has a proof
of length \(O_F(\log(n+2))\). A fixed
term context turns every closed proof of \(Q_n\) into an ordinary
program computing \(f_n\).
\end{theorem}
\begin{proof}
Use \(Q_n=S_{M_F}(\num n)\). Equation~\eqref{eq:unique} gives the
length estimate, and Lemma~\ref{lem:unique} gives inhabitation. Let
\(\rho_M:\prod_{x:\N}\isProp(S_M(x))\) be the uniform proof from that
lemma. The term \(\rho_{M_F}\,\num n\) proves \(\isProp(Q_n)\). Its
source comprises a fixed proof for \(M_F\), an application, and the
binary numeral for \(n\), giving the claimed length. For any closed
\(u:Q_n\), the program \(W[u]\) reads the digits of the first
field of \(u\). That field is \(m_k\) for \(k=F(n)+c\). It follows that
\(\sz u+c\ge\sz{W[u]}\ge K_{\T}(h_k)>F(n)+c\), as required.\qed
\end{proof}

For example, \(F(n)=2^{2^n}\) gives logarithmic-size types \(A_n\) and \(Q_n\). Both types specify the same Boolean function, and every program computing it has length greater than \(2^{2^n}\). Projecting the answers from a proof gives the same lower bound on proof length.

\section{Recovering Hidden Bits with an Exterior Oracle and Feedback}\label{sec:puncture}

Consider two adjacent words in an infinite sequence. Suppose a certificate for the first word records when the computation producing both words first halts. Given the public stage \(n\), a fixed program can use that time to recover the second word. A certificate of length \(\ell\) therefore gives an exact predictor with empty advice and cost at most \(\ell+c\), for a fixed constant \(c\). If every exact predictor costs at least \(r\) bits, the certificate requires at least \(r-c\) bits. We measure recovery for either word individually and for both words together. The predictor may read every bit outside the hidden positions, choose the order in which to visit them, and learn the true bit after each prediction. Section~\ref{sec:certification} uses the lower bound for exact recovery. For the sequence constructed here, predicting all \(N\) bits of a hidden block correctly requires at least \(N-O(1)\) bits of program and advice even when the other block is exposed. The bounds for approximate recovery quantify how this cost changes with the number of errors allowed.

\paragraph{Prediction Model.}
Write \(X:\N\to\{0,1\}\) for an external sequence. It is \emph{externally computable} if a single algorithm in the metatheory computes \(X(i)\) from \(i\) for every \(i\in\N\). For a finite set
\(J\subseteq\N\), the exterior oracle \(X^{\setminus J}\) agrees with \(X\)
outside \(J\) and returns zero on \(J\). At stage \(n\), fix positive lengths \(m_0(n)\) and \(m_1(n)\).
The first interval \(I_{n,0}\) starts at \(b_n\) and has length \(m_0(n)\).
The second, \(I_{n,1}\), immediately follows it and has length \(m_1(n)\). Choose a nonempty \(S\subseteq\{0,1\}\), put
\(J=\bigcup_{j\in S}I_{n,j}\), and write \(N=\#J\).
If \(j_0<\cdots<j_{N-1}\) enumerate \(J\), the hidden word is
\((X(j_0),\ldots,X(j_{N-1}))\).
The public data are \(n,b_n,m_0(n),m_1(n),S\), and an allowed number of
errors \(d\). Fix primitive-recursive encodings of finite tuples and binary
strings by natural numbers, with primitive-recursive projections, string
length, and digit access. For a string, prepending a \(1\) before reading its digits in base two preserves any leading zeros.

A predictor consists of a finite binary advice string \(a\) and a closed term of \(\T\) with type
\[
  p:(\N\to\B)\to\N\to(\N\times\B).
\]
Its cost is \(\sz p+\sz a\), where \(\sz p\) is the source length of the term and \(\sz a\) is the number of bits in the advice string. The advice may be chosen for the particular sequence and task. The arguments of \(p\) are the exterior oracle and a code for the public data, advice, and history. Its output is an absolute position in the sequence and a predicted bit. The history lists
the positions already visited and their true bits. The protocol uses the
proposed position if it is fresh and belongs to \(J\), and the least unused
position in \(J\) otherwise. It predicts the proposed bit at that position
and then reveals the true bit, as in string guessing with known history~\cite{StringGuessing}. This protocol visits each position exactly
once in \(N\) rounds.
For a fixed interval schedule \((b_n,m_0(n),m_1(n))_{n\in\N}\), write
\(R_X(n,S,d)\) for the minimum of \(\sz p+\sz a\) over all pairs \((p,a)\)
that complete the protocol with at most \(d\) errors using \(X^{\setminus J}\).
Each instance \((n,S,d)\) has its own minimum.
External computability of \(X\) supplies an algorithm in the metatheory.
A sequence computed by a closed term \(r:\N\to\B\) of \(\T\) admits
a fixed exact predictor with empty advice. It applies \(r\) to the
absolute position of each hidden bit.
Theorem~\ref{thm:exterior} constructs a sequence for which the bounds on \(R_X\) hold at every stage for either designated block or for both together.

We use the pure, normalizing presentation of \(\T\) with deterministic
ground evaluation. We type-check the predictor with the oracle as an ordinary
argument of type \(\N\to\B\). A call to \(X^{\setminus J}\) evaluates its argument to a numeral
with value \(k\), records \(k\), and returns the canonical Boolean representing
\(X^{\setminus J}(k)\). The trace of a round includes every query made while
computing the proposed position and the numerical value of the predicted bit.
A Boolean oracle has \emph{finite support}
if the set of indices where it returns \(1\) is finite. Two properties of this evaluation let us
construct the sequence in finite stages. With a
finite-support oracle, each well-typed ground prediction terminates, and a
completed trace is reproduced by any oracle agreeing on its finitely many
queries. For the first fact, a finite-support oracle can be implemented by a closed finite
lookup function. Substitution of this function simulates each ordinary
reduction and each query on a numeral by typed reduction (the lookup can
be chosen strict in its numerical argument). Normalization and canonical
forms give the ground result. For the second fact, induction on the
deterministic evaluation trace gives the same next step and answer at every
query. The same argument applies to a finite sequence of calls with the
same revealed history.

\begin{theorem}[Recovery with exterior access and feedback]\label{thm:exterior}
For any two positive total computable length functions \(m_0,m_1\), there
are an externally computable binary sequence \(X\) and a computable sequence of starting positions
\(b_n\), with the interval pairs disjoint and in increasing order. Exact
recovery of the \(N\) hidden bits costs \(R_X(n,S,0)=N+O(1)\), uniformly
over all stages \(n\) and nonempty masks \(S\subseteq\{0,1\}\).
For each allowed number of errors \(0\le d\le N\), put
\[
  V(N,d)=\sum_{i=0}^{d}\binom Ni,\qquad
  B(N,d)=N-\log_2 V(N,d).
\]
There is a constant \(c\) of the presentation such that, simultaneously for all \(n,S,d\),
\begin{equation}
\begin{split}
  B(N,d)-2\log_2(d+1)-5
     &< R_X(n,S,d)\\
     &\le B(N,d)+\log_2(N+1)+c .
\end{split}                                                     \label{eq:profile}
\end{equation}
One fixed typed decoder attains the upper bound for all instances by
varying its advice.
\end{theorem}

\begin{proof}
We first count the words on which one predictor succeeds. Fix the public
data, the program, its advice, and an exterior oracle for which every
choice of the \(N\) hidden bits yields \(N\) completed rounds. Ground
evaluation gives this property for each finite-support oracle used below.
Associate to a hidden
word its \(N\)-bit sequence of mistakes in chronological order. This map is
a bijection. To invert it, replay the first prediction and use the first
mistake bit to recover the true answer at its chosen position. Feed that
answer back, recover the next position and true answer, and continue. The
rule for fresh positions fills all \(N\) entries. Thus, exactly \(V(N,d)\)
words yield at most \(d\) mistakes for each such adaptive predictor.

At the start of stage \(n\), the values \(X(i)\) have been fixed for all \(i<b_n\).
Initially, \(b_0=0\). We first find two blocks for which, with zeros in all later positions, each tested predictor makes more than its allowed number of errors. We then start the next stage beyond every position those predictors queried, so each predictor receives the same answers in the final sequence.

Independently choose the two proposed block words
uniformly, and temporarily fill all later positions with zero. For a fixed
mask \(S\), condition on the word in the other block if there is one.
The exterior oracle is now fixed and the hidden word remains uniform. A
particular predictor succeeds with probability \(V(N,d)/2^N\).

For this mask and radius, test all pairs of combined length \(k\) satisfying
\[
       32\,2^k(d+1)^2 V(N,d)\ \le\ 2^N.
\]
For fixed \(N\) and \(d\), this inequality lets us compute the finite set of program-and-advice lengths to test. An empty test set contributes
zero to the probability of success. For a nonempty test set, let \(s\) be
the largest admissible length. Each program \(p\) of length
at most \(s\) admits fewer than \(2^{s-\sz p+1}\) advice strings within
the budget. Its extensions to length \(s\) occupy \(2^{s-\sz p}\)
positions among the \(2^s\) binary strings, and distinct programs have
disjoint extensions by prefix-freeness. Summing over these programs gives
fewer than \(2^{s+1}\) tested pairs. The probability of success by any tested pair is at most
\(1/(16(d+1)^2)\), both conditionally and after averaging.
Since \(\sum_{d\ge0}(d+1)^{-2}\le 1+\int_1^\infty x^{-2}\,dx=2\),
summing over radii and the three masks gives probability at most \(3/8\).
Thus, for at least \(5/8\) of the word pairs, every predictor making at most \(d\) errors has combined length \(k\) with \(32\,2^k(d+1)^2 V(N,d)>2^N\).
This holds simultaneously for all three masks and all radii.

Choose the lexicographically first such pair. To find it, enumerate the finitely many candidates, type-check the programs, and run
the finite protocols with their finite-support exterior oracles. For the
chosen pair, record all exterior query indices in all tested protocols.
Choose \(b_{n+1}\) to be the least integer such that \(b_{n+1}\ge b_n+m_0(n)+m_1(n)\)
and \(b_{n+1}>i\) for every recorded query index \(i\). Fix the new blocks and the intervening
zeros through position \(b_{n+1}-1\). For each tested protocol, all answers
to its exterior queries and all its revealed hidden bits are now permanent.
Induction on the rounds and on each query trace shows that the final infinite
oracle reproduces the tested run. The lower bound therefore holds with
access to the entire exterior of \(J\) in the final sequence.

The construction is deterministic, each stage terminates, and the fixed
prefix grows by at least \(m_0(n)+m_1(n)\) positions at stage \(n\).
On input \(i\), running stages until the
prefix includes position \(i\) computes \(X(i)\). For this sequence, every
successful typed predictor of combined length \(k\) satisfies
\(32\,2^k(d+1)^2 V(N,d)>2^N\). Taking logarithms gives the strict
lower inequality in~\eqref{eq:profile}.

For the upper bound, a fixed decoder uses a covering of the \(N\)-dimensional
Boolean cube by radius-\(d\) Hamming balls. Whenever \(u\) words remain
uncovered, summing over all possible centers counts exactly \(uV(N,d)\)
center--word incidences. A center of maximum coverage therefore leaves at
most \(u(1-V(N,d)/2^N)\) words uncovered. Starting with the entire cube,
at most
\[
        M=\left\lceil (N+1)2^N/V(N,d)\right\rceil
\]
choices suffice, since \(2^N\exp(-(N+1))<1\).
The lexicographically first maximizing center at each step is found by
bounded finite search. Word enumeration, coverage tests and the loop of
length \(M\) are primitive recursive and hence definable in \(\T\).
Advice supplies the index of a center covering the actual hidden word.
For \(r=0,\ldots,N-1\), the decoder predicts bit \(r\) of that center at position \(j_r\). Since the center lies within Hamming distance \(d\) of the hidden word, the decoder makes at most \(d\) errors. The index of the center costs at most \(\lceil\log_2 M\rceil\) bits and the
decoder has fixed source. This proves the upper inequality. At \(d=0\),
the hidden word itself serves as \(N\)-bit advice to a fixed decoder
that reads its digits in order. Here, \(B(N,0)=N\), so the lower bound
gives the matching estimate within a constant.\qed
\end{proof}

Taking \(S=\{0,1\}\) gives the exact-recovery estimate for the sum
of the two block lengths. Each individual block has the same estimate
with the other block exposed. For fixed \(0<\delta<1/2\) and
\(d=\lfloor\delta N\rfloor\), the elementary binomial estimate gives
\(R_X(n,S,d)=N(1-H_2(\delta))+O_\delta(\log(N+2))\), where
\(H_2(x)=-x\log_2 x-(1-x)\log_2(1-x)\). Indeed, \(V(N,d)\) lies between
\(\binom Nd\) and \((N+1)\binom Nd\) in this range. Stirling's formula therefore gives
\(\log_2 V(N,d)=NH_2(\delta)+O_\delta(\log(N+2))\).

\section{Certification Cost Relative to the Shortest Implementation}\label{sec:certification}

The certification cost of an inhabited certificate type \(C\) is \(L_{\T}(C)\), the source length of a shortest closed proof of \(C\). At stage \(n\), exact recovery of the first word gives a lower bound on its shortest implementation length \(K_n\), and a literal copy of the word gives an upper bound of the same order. Exact recovery of the second word gives a lower bound on the length of a certificate for the first, because the public stage \(n\) and the recorded time suffice to compute the second. For every total computable \(G:\N\to\N\), we obtain a family in which the shortest certificate for the first word has more than \(G(K_n)\) bits for all sufficiently large \(n\).

Fix algorithms computing the positive block lengths \(m_0,m_1\), and let
\(D_{\mathrm{stage}}\) be the deterministic stage machine obtained from these
algorithms by the construction in the proof of Theorem~\ref{thm:exterior}.
On input \(n\), it executes the construction through stage \(n\), encoding
each chosen word \(w\) of public length \(m\) as \(\sum_{i<m}w(i)2^i\).
It returns the code of the ordered pair of these numbers, in block order,
using the fixed primitive-recursive tuple encoding.
The two blocks start at \(s_{n,0}=b_n\)
and \(s_{n,1}=b_n+m_0(n)\), respectively. For \(j\in\{0,1\}\), define
the observable function \(f_{n,j}:\N\to\{0,1\}\) on local indices by
\[
  f_{n,j}(i)=
  \begin{cases}
    X(s_{n,j}+i) & \text{if } i<m_j(n),\\
    0            & \text{if } i\ge m_j(n).
  \end{cases}
\]
Let \(\HaltTime(x)\) be the type of witnesses to the first halting time of \(D_{\mathrm{stage}}(x)\), namely
\[
 \HaltTime(x)=\sum_{t:\N}\Id_{\N}(\mathsf{firstFlag}_{D_{\mathrm{stage}}}(x,t),1).
\]
The flag tests whether the first halt occurs at exactly \(t\).
The internal proof in Lemma~\ref{lem:unique} gives
\(\prod_{x:\N}\isProp(\HaltTime(x))\) by its comparison of times and uniqueness
of natural-number identity proofs. For \(h:\HaltTime(x)\), compute \(v_j(x,h)\)
by simulating the machine on \(x\) for \(\pi_1 h\) steps. On a halted
configuration, return component \(j\) of the coded output pair, numbering
components from zero. On a running configuration, return zero. Define the types
\begin{equation}
 C_j(x)=\sum_{h:\HaltTime(x)}\sum_{w:\N}\Id_{\N}(w,v_j(x,h)),
 \qquad C_{n,j}=C_j(\num n),\quad j\in\{0,1\}.                 \label{eq:certpair}
\end{equation}
A certificate of type \(C_j(x)\) stores the numerical code of word \(j\) in its \(w\)-field. Its \(h\)-field records the first halting time of the computation that produces both words.
For each closed \(u:C_{n,j}\), the observation \(\lambda i:\N.\,\bit(\pi_1(\pi_2 u),i)\) reads the digits of this code and computes \(f_{n,j}\).

We call the two families \emph{uniformly equivalent} if fixed terms give maps \(C_0(x)\to C_1(x)\) and \(C_1(x)\to C_0(x)\) for every \(x:\N\), together with proofs, also uniform in \(x\), that each composite is pointwise equal to the corresponding identity.

For the task with \(S=\{1\}\) and \(d=0\), a \emph{clock} consists of a
finite binary advice string \(a\) and a closed term
\(q:(\N\to\B)\to\N\to\N\). Its inputs are the exterior oracle
\(X^{\setminus I_{n,1}}\) and a code for the public data and \(a\).
The clock is \emph{sufficient at stage \(n\)} if its output is at least
the first halting time of \(D_{\mathrm{stage}}(n)\). Its cost is
\(\sz q+\sz a\).

\begin{theorem}[Certification cost versus shortest implementation]\label{thm:certgap}
For every total computable \(G:\N\to\N\), the construction can be chosen so
that the families \(C_0(x)\) and \(C_1(x)\) are uniformly equivalent in \(\T\).
For every \(n\in\N\) and \(j\in\{0,1\}\), the type \(C_{n,j}\) is an inhabited
subsingleton of size \(O_G(\log(n+2))\). Each
\(\isProp(C_{n,j})\) has a proof of length \(O_G(\log(n+2))\). Every closed proof
of \(C_{n,0}\) gives the same \(f_{n,0}\) by a fixed projection and digit
lookup. With \(K_n=K_{\T}(f_{n,0})\), for all sufficiently large \(n\),
\[
          K_n=\Theta(n+1),\qquad L_{\T}(C_{n,0})>G(K_n).
\]
For the same \(n\), every sufficient clock for the second word costs more
than \(G(K_n)\) bits of program and advice.
\end{theorem}

\begin{proof}
For each \(v:\N\), the type \(\sum_{w:\N}\Id_{\N}(w,v)\) is \emph{contractible}. Its center is \((v,\refl)\), and identity elimination gives an identity from this center to every element of the type. Thus, projection onto \(h\) in
\eqref{eq:certpair} is an equivalence to \(\HaltTime(x)\), with section
\(h\mapsto(h,v_j(x,h),\refl)\). To convert a certificate, project to its witness \(h:\HaltTime(x)\) of the first halting time and apply the section for the other word. These terms and the identities for their composites are uniform in \(x\). They give a uniform equivalence
between the two families of certificate types and uniform proofs of their subsingleton
property. Let \(t_n\) be the first halting time on input \(n\).
Then \(h_n=(\num{t_n},\refl)\) inhabits \(\HaltTime(\num n)\), and
\((h_n,v_j(\num n,h_n),\refl)\) inhabits \(C_{n,j}\). Each \(C_{n,j}\) is obtained by substituting the binary numeral for \(n\) into the fixed expression \(C_j(x)\), so its size is \(O_G(\log(n+2))\). Applying a uniform subsingleton proof
to that numeral likewise gives a proof of logarithmic length.

Set \(m_0(n)=n+1\). Let \(U(n)=a+b(n+1)\), with fixed positive integer
constants chosen so that every word of length \(n+1\) has a zero-padded
digit-lookup implementation of length at most \(U(n)\), as in
Lemma~\ref{lem:diagonal}. The block lengths must be fixed before the first word is selected. Its literal encoding gives \(K_n\le U(n)\) for every possible choice. Since \(G\) need not be monotone, we bound \(G(K_n)\) by taking the maximum over all lengths up to \(U(n)\). Set
\[
     g(n)=\max_{0\le v\le U(n)}G(v),\qquad
     m_1(n)=2\bigl(n+g(n)+2\bigr).
\]
Both block-length functions are total and computable, so the exterior theorem applies.
For the lower bound on \(K_n\), a fixed context turns any exact
ordinary implementation of \(f_{n,0}\) into a predictor that visits the
first word in order, with empty advice. By~\eqref{eq:profile} at \(d=0\)
and \(S=\{0\}\),
\(K_n\ge n+1-O(1)\), proving the linear estimate.
For each external \(n\), the completed run supplies an inhabitant of
\(C_0(\num n)\). If a single closed term \(s:\prod_{x:\N}C_0(x)\) supplied
such certificates uniformly, applying the fixed stored-word observation
to \(s\,\num n\) would give an implementation of \(f_{n,0}\) of length
\(O(\log(n+2))\), contradicting the linear lower bound on \(K_n\).

Fix \(S=\{1\}\) and \(d=0\), and let \(t\) be the output of a sufficient
clock at stage \(n\). A fixed predictor context simulates
\(D_{\mathrm{stage}}(n)\) for \(t\) steps, reads its second output, and predicts the
bits in order. It runs the clock on the same oracle and public
data on each round, forwarding the original advice. If the simulation is
still running, the predictor proposes the next position in order and predicts bit zero. The context contains the
clock procedure once. Consequently, its length overhead is \(O_G(1)\),
and~\eqref{eq:profile} gives the clock lower bound
\[
       m_1(n)-O_G(1).
\]
The exterior contains the entire first word as well as all bits outside
the pair. Since \(m_1(n)=2(n+g(n)+2)\), the displayed bound exceeds \(g(n)\)
for all sufficiently large \(n\). Finally,
any closed proof \(u:C_{n,0}\) yields a sufficient clock with empty advice
and procedure
\[
  q_u=\lambda o:(\N\to\B).\,\lambda z:\N.\,\pi_1(\pi_1 u).
\]
This procedure returns the recorded first halting time for every oracle \(o\)
and input code \(z\). Its source contains \(u\) once, so \(\sz{q_u}\le\sz u+O(1)\).
Absorbing this constant in the same estimate proves
\(L_{\T}(C_{n,0})>g(n)\ge G(K_n)\).\qed
\end{proof}

The numerical separation also follows from a product of subsingletons. Apply
Theorem~\ref{thm:unique} with \(F(n)=n\), and denote the resulting proposition by \(P_n\).
By Theorem~\ref{thm:main}, its observable function
has shortest implementation length \(k_n\) with \(n<k_n\le U(n)\) for some linear
\(U:\N\to\N\). Set \(H(n)=c+\max_{v\le U(n)}G(v)\), where \(c\) bounds
the source overhead of the second projection. Applying both theorems with
\(F=H\) gives a subsingleton \(R_n\) with observable function \(f_n^R\)
such that \(L_{\T}(R_n)>H(n)\) and \(K_{\T}(f_n^R)>H(n)\).
Projecting any proof of \(P_n\times R_n\) onto \(R_n\) gives
\(L_{\T}(P_n\times R_n)>G(k_n)\).
The two product families \(P_n\times R_n\) and \(R_n\times P_n\) are
uniformly equivalent by \((p,r)\mapsto(r,p)\). Observing the first
factor in each order gives shortest implementation lengths \(k_n\)
and \(K_{\T}(f_n^R)>G(k_n)\), respectively.

For \(u:C_{n,0}\), the observation reads the bits of the stored first word.
The map to the second certificate type also has access to the
recorded halting time and uses it to recover the second word.
Reusing the common halting time keeps the two shortest proof lengths
within logarithmically many bits of one another. The shortest program that computes the bits of the second word can nevertheless
be much longer than the shortest program for the first.

\begin{corollary}[Observable functions of equivalent types]\label{cor:equivalence}
For the family of Theorem~\ref{thm:certgap}, write \(K_{n,j}=K_{\T}(f_{n,j})\).
Then
\[
  \bigl|L_{\T}(C_{n,1})-L_{\T}(C_{n,0})\bigr|=O_G(\log(n+2)),
  \qquad K_{n,1}>G(K_{n,0})
\]
where the strict inequality holds for all sufficiently large \(n\).
\end{corollary}
\begin{proof}
Specializing either uniform map between the certificate types to \(\num n\) costs
\(O_G(\log(n+2))\) bits. Applying it to a shortest proof of its domain
uses the proof once. The two directions give the absolute difference
bound. Given any exact implementation of \(f_{n,1}\), a fixed context
uses it to predict the second word in order, with empty advice. Exact
recovery therefore gives \(K_{n,1}\ge m_1(n)-O(1)\). The choice of
\(m_1(n)\) gives \(m_1(n)-O(1)>g(n)\ge G(K_{n,0})\) eventually.\qed
\end{proof}

For example, take \(G(k)=2^{2^k}\). For all sufficiently large \(n\), every
exact program for the second word has length greater than
\(2^{2^{K_{n,0}}}\). A reader holding a certificate for the first word
can recover the second by simulating the common computation on the public input \(n\) for the
recorded time.

\section{What Fits in a Common Reading Budget?}\label{sec:logical}

Under Curry--Howard, the type \(A_n\) of Theorem~\ref{thm:main} expresses
\[
  \forall i:\N\;\exists b:\B\;\exists t:\N\quad
        \readout_{M_F}(\num n,t,i)=1+\val(b).
\]
Here, \(\forall\) denotes a dependent product and each \(\exists\) a dependent sum. At input \(i\), a proof supplies the witnesses \(b,t\) and an identity certifying the bit at that time. The type \(Q_n\) of Theorem~\ref{thm:unique} expresses the existence of the output and first halting time of the same machine. A short proof of \(\isProp(Q_n)\) establishes that \(Q_n\) is a mere proposition. The completed run supplies an inhabitant of \(Q_n\). We ask whether the statement, a program computing the specified function, and a proof can each be written in at most \(H\) bits.

\begin{corollary}[A common reading budget]\label{cor:human}
For every total computable \(F:\N\to\N\) and every sufficiently large \(H\), there are an inhabited dependent function type \(A\) and an inhabited subsingleton type \(Q\) such that the Boolean observation \(\obs[-]\) for \(A\) and the word-reading context \(W[-]\) for \(Q\) yield the same external function \(f\). The lengths of \(A\), \(Q\), and a shortest proof of \(\isProp(Q)\) are each \(O_F(\log(H+2))\) and hence at most \(H\) bits. Moreover,
\[
    \max\{H,F(H)\}<\min\{L_{\T}(A),L_{\T}(Q),K_{\T}(f)\}.
\]
\end{corollary}
\begin{proof}
Apply Theorems~\ref{thm:main} and~\ref{thm:unique} at \(n=H\) with the total computable bound \(n\mapsto\max\{n,F(n)\}\). This gives the three strict lower bounds, and the logarithmic upper bounds are at most \(H\) for sufficiently large \(H\).\qed
\end{proof}

For the second proposition, an exact implementation also fits within the reading budget.

\begin{corollary}[Readable answers and long certificates]\label{cor:certbudget}
For every total computable \(P:\N\to\N\) and every sufficiently large \(H\), there is an inhabited subsingleton type \(C\) whose stored-word observation, defined after~\eqref{eq:certpair}, computes a function \(f\) such that
\[
 \max\{\sz C,L_{\T}(\isProp(C)),K_{\T}(f)\}\le H,\qquad
 L_{\T}(C)>\max\{H,P(H)\}.
\]
\end{corollary}
\begin{proof}
Apply Theorem~\ref{thm:certgap} with
\[
       G(k)=\max\bigl(\{k^2\}\cup\{P(j):0\le j\le k^2\}\bigr).
\]
Fix a positive integer \(b\) with \(K_n\le b(n+1)\) for all sufficiently large \(n\), and take \(n=\lfloor H/(2b)\rfloor\). Then \(K_n\le H\) for large \(H\). The linear lower bound on \(K_n\) gives \(K_n^2\ge H\) eventually, so \(G(K_n)\ge\max\{H,P(H)\}\). Choose \(C=C_{n,0}\) and \(f=f_{n,0}\). The type and the specialized proof of \(\isProp(C)\) both have logarithmic length in \(H+2\), and \(L_{\T}(C)>G(K_n)\).\qed
\end{proof}

\section{Discussion}\label{sec:discussion}

Suppose, for the sake of illustration, that a reader can work through at most one million bits of formal source. An AI system returns a program whose specification the reader understands but whose implementation is too long to read in full. It is natural to ask for a shorter program. A mathematician faced with a long proof of a short proposition might likewise ask for a more economical argument. Can both requests be impossible to meet within the reader's budget?

Let \(H\) denote the reader's limit and take \(F(n)=n\) in Corollary~\ref{cor:human}. The resulting proposition \(Q_H\) describes a fixed rule for selecting a word and gives \(H\) in binary. Its length is therefore at most \(a+b\lceil\log_2(H+2)\rceil\) bits for constants \(a,b\) of the chosen encoding. The rule selects a word whose table differs from that of each Boolean program of at most \(H+c\) bits, where \(c\) covers the cost of extracting the answers from a proof. An exact program of at most \(H\) bits would contradict this choice directly. A proof of at most \(H\) bits would do so as well, since its extracted program has at most \(H+c\) bits. Thus, for every sufficiently large \(H\), the proposition fits within the reader's limit while every proof of it and every exact implementation of its answers in \(\T\) exceed that limit. For the million-bit reader, it suffices that \(a+20b\le 10^6\) for the statement to fit. Every proof and every exact implementation of this instance requires at least \(1{,}000{,}001\) bits.

What can the reader understand about a word whose bits are so costly to compute? Consider a proposed Boolean program of at most \(H\) bits. Before seeing the word or running the program, the reader can predict that it will give the wrong answer with probability greater than \(1/4\) when the input is drawn uniformly from the first \(8(H+c+1)\) positions (Theorem~\ref{thm:main}). To see why, mark every table that agrees with some program of at most \(H+c\) bits on at least three quarters of the positions. Counting shows that some tables remain unmarked, and the rule selects one of them. The reader can thus say how well any proposed shortcut could perform without inspecting the selected word entry by entry.

Even having a program the reader can inspect need not put a proof within reach. In Corollary~\ref{cor:certbudget}, a short program answers every query by looking up a bit in a table. What still calls for proof is that the table contains the first output of the specified computation. Every certificate in \(\T\) records the first halting time. Given the input, we can run the machine for that many steps and read the second word. A proof within budget would therefore contradict the lower bound on the program length needed to recover that word exactly.

The reader could even give a machine a short instruction that recovers a shortest proof. Given \(Q_H\), enumerate binary strings in order of length and stop at the first one that checks as a closed proof of \(Q_H\). Checking is decidable and \(Q_H\) is inhabited, so the search eventually succeeds for each \(H\). This instruction runs in the metatheory. If a single closed term \(s\) in \(\T\) supplied such proofs from \(H\), then \(s\,\num H\) would already be a proof of \(Q_H\) with only \(O(\log(H+2))\) bits of source, contradicting the lower bound for large \(H\). A reader can thus understand how to obtain a shortest proof and why the procedure terminates, even when the proof it returns exceeds the reading budget. A more intelligent search might find a proof much sooner than enumeration does, even where both methods must return a long certificate.

As AI systems take on more of the work of writing programs and finding proofs, it may become commonplace to understand a question while relying on a solution too long to read in full. We might think of superintelligence as a spacecraft for exploring the infinite universe of proofs and programs. The examples here suggest how we could choose a destination beyond our own cognitive reach. Within a finite reading budget, we can describe exactly what would count as solving a problem, even when every implementation and every proof that supplies its answers in \(\T\) exceeds that budget. What might such an expedition bring back? A complete certificate would let an independent checker verify that the original question had been answered. A short explanation could let the person who posed the question draw a further inference. The error bound above is one such inference. In this way, we might be able to explore broader new regions of mathematics and computer science beyond what any one person can survey and still understand something of what we find there.

\begingroup
\let\textbf\textmd

\endgroup
\end{document}